\documentclass[11pt]{article}

\usepackage[final]{acl}

\usepackage{times}
\usepackage{latexsym}
\usepackage{amsmath}
\usepackage{fvextra}
\DefineVerbatimEnvironment{aprompt}{Verbatim}{
  fontsize=\footnotesize,
  breaklines=true,
  breakanywhere=true
}
\usepackage[T1]{fontenc}
\usepackage[utf8]{inputenc}
\usepackage{amsfonts}

\usepackage{microtype}

\usepackage{inconsolata}

\usepackage{graphicx}
\usepackage{booktabs}
\usepackage{xspace}
\newcommand{\snopd}{SN-OPD\xspace}
\title{What Words Cannot Carry: Paralinguistic Listening Notes \\for On-Policy Speech Language Model Distillation}

\author{
  \textbf{Qiyang Sun\textsuperscript{1}},
  \textbf{Hao Yang\textsuperscript{2}},
  \textbf{Jiabin Xue\textsuperscript{3}},
  \textbf{Yupei Li\textsuperscript{1}},
\\
  \textbf{Xiaoliang Wu\textsuperscript{4}},
  \textbf{Xiaoyang Luo\textsuperscript{5}},
  \textbf{Berrak Sisman\textsuperscript{6}},
  \textbf{Bj\"{o}rn W. Schuller\textsuperscript{1,7}}
\\
\\
  \textsuperscript{1}Imperial College London, UK,
  \textsuperscript{2}Monash University, Australia,
  \textsuperscript{3}Independent Researcher, China,
\\
  \textsuperscript{4}University of Southampton, UK,
  \textsuperscript{5}Beijing Language and Culture University, China,
\\
  \textsuperscript{6}Johns Hopkins University, USA,
  \textsuperscript{7}Technical University of Munich, Germany
\\
}

\begin{document}
\maketitle
\begin{abstract}
A transcript preserves a speaker's words but omits the hesitation, stress or shift in tone that makes a different reply appropriate. In on-policy distillation from text-only language models to speech language models (SLMs), a transcript-only teacher's KL objective penalises conditional mutual information between the student's reply and the audio given the transcript. We introduce Shared-Note On-Policy Distillation (\snopd{}), a two-stage method. Stage~A trains the SLM to write compact paralinguistic listening notes, and Stage~B freezes the acoustic projector while aligning student and teacher predictions via reverse KL given the student's own note. Supplying identical gold notes on EchoMind-Human Level-2 separates using a cue from recognising it: 120 updates with a transcript-only teacher lower a 7B student's accuracy from 75.3\% after Stage~A to 67.8\%, whereas sharing its note raises accuracy to 78.1\%. With self-generated notes, Stage~B lifts the 7B student from 65.9\% to 69.7\%, while a 30B student already reaches 73.9\% after Stage~A and 74.1\% after Stage~B; both surpass a privileged-caption baseline whose teacher reads annotated cues during training. Zero-shot gains across six MMSU paralinguistic and prosodic tasks, reaching 62.4\% on 7B and 69.4\% on 30B, likewise arise mainly in Stage~A. On EchoMind-Human dialogue, two text judges rate 7B \snopd{} above transcript-only distillation, while differing on whether Stage~B improves further over Stage~A.
\end{abstract}

\section{Introduction}

Spoken dialogue systems commonly transcribe a user's utterance before a text-based dialogue model generates a reply \citep{ji2024wavchat}. Even an accurate transcript omits details of how the words were spoken \citep{bartelds2026real}. A shift in sentence stress can change the intended meaning of an utterance, while a sigh or hesitation can change which reply is appropriate \citep{yosha2026stresstest,wei2026interplay}. Speech language models (SLMs) can condition their responses directly on the speech signal \citep{xu2025qwen3,team2025longcat}. Yet, a model that recognises a vocal cue when asked about it may still overlook that cue when inferring the speaker's intent or choosing a reply \citep{zhou2026echomind,sun2026clash}.

On reasoning tasks for which the words alone determine the answer, an SLM can perform better with a transcript than with the corresponding recording \citep{xiang2025understanding,hsu2026geometricalignmentfunctionalequivalence}. This gap motivates cross-modal distillation, in which a text model guides a speech model on paired speech and text inputs \citep{wang2026cross}. In on-policy distillation, the teacher provides feedback on responses generated by the student \citep{agarwal2024policy,gu2024minillm}. X-OPD obtains this feedback from an external text teacher \citep{cao2026x}, while CORD uses the SLM's own text branch to guide audio-conditioned reasoning \citep{hu2026cord}. X$^{3}$-OPD extends the information available to the teacher through training-time captions that can describe the prosody of spoken dialogue \citep{fu2026x}.

\begin{figure}[t]
    \centering
    \includegraphics[width=0.96\columnwidth]{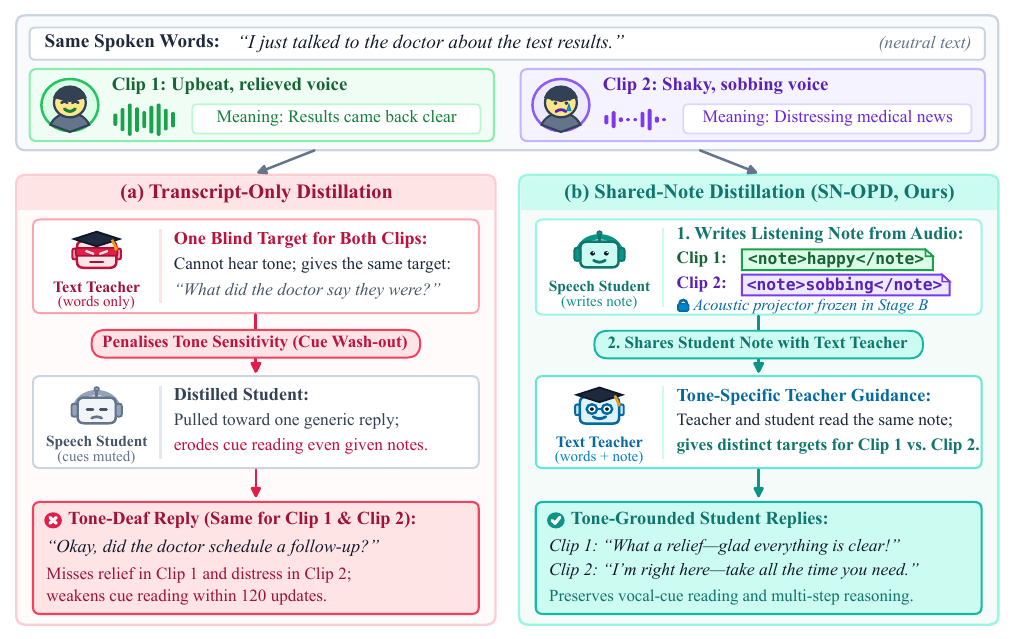}
    \caption{Teacher access to vocal delivery. A speaker mentions test results in a relieved or sobbing voice. \textbf{(a)} A transcript-only teacher gives identical targets to both clips. \textbf{(b)} In \snopd{}, the student writes a listening note so the text teacher supplies delivery-specific feedback.}
    \label{fig:motivation}
\end{figure}

The difficulty arises when different deliveries of the same words call for different replies. Given the same transcript and question, a transcript-only teacher assigns the same target distribution to both recordings. We show that the expected reverse KL loss then penalises the information that the student's reply carries about the audio beyond the transcript. A listening note gives the teacher access to some of that information. If the student reports a hesitation, for example, the teacher can take it into account when scoring a reply. Figure~\ref{fig:motivation} illustrates how sharing a listening note lets the teacher distinguish between two deliveries of the same words.

We introduce \emph{Shared-Note On-Policy Distillation} (\snopd{}), where the speech student and text teacher condition on the same student-generated listening note. Stage~A trains the student on EchoMind-Synthesis \citep{zhou2026echomind} to summarise vocal delivery in a compact note. In Stage~B, both models read the student's note alongside the transcript while the student also hears the audio; we freeze the acoustic projector and align the decoder with the teacher via pure reverse KL. At inference, the student writes its own note and answers alone. Starting from a shared Stage~A checkpoint per seed, we vary whether the Stage~B teacher receives the student's note, a neutral note or no note, then evaluate all variants on identical test notes to isolate cue use from note quality.

We make three contributions:
\begin{itemize}
    \item We connect the information penalty to a measurable loss in the student's ability to use a vocal cue. On EchoMind-Human Level-2, Qwen2.5-Omni-7B achieves 75.3\% accuracy with gold notes after Stage~A. Across five seeds, 120 response updates reduce mean accuracy on those same notes to 67.8\% with a transcript-only teacher and 64.8\% with a neutral-note teacher. Sharing the student's own note with the teacher raises it to 78.1\%.

    \item We evaluate \snopd{} on a 7B dense student and a 30B mixture-of-experts student with 3B active parameters. Both outperform privileged-caption X$^{3}$-OPD on EchoMind-Human Level-2 with 120 reply updates, compared with 230 for the baseline. The 7B student improves from 65.9\% after note supervision to 69.7\% after distillation. The 30B student already reaches 73.9\% after note supervision and scores 74.1\% with the full method.

    \item We distinguish the gains from learning to write notes from those of sharing them during distillation. On six MMSU subsets covering paralinguistic and prosodic reasoning \citep{wang2026mmsu}, the 7B student achieves 62.4\% zero-shot accuracy both after Stage~A and with \snopd{}. On 300 EchoMind-Human dialogue prompts, Gemini-3.1-Pro and Qwen3-30B-A3B both rate our student's replies above those from blind X-OPD and ParaBridge \citep{wang2026parabridge}, with comparable scores for X$^{3}$-OPD. In a separate experiment with Qwen3-Omni-30B-A3B-Instruct, a single-stage joint variant improves five-way response selection on ESD \citep{zhou2021seen} from 34.7\% to 48.0\%.
\end{itemize}

\section{Related Work}
\label{sec:related-work}

\paragraph{Teacher inputs in speech distillation.}
Offline alignment methods such as DeSTA2.5-Audio prompt a text model with structured audio descriptions to generate static training targets \citep{lu2026desta2}, whereas on-policy distillation scores student rollouts directly \citep{agarwal2024policy,gu2024minillm}. X-OPD queries an external text teacher on speech-conditioned rollouts \citep{cao2026x}, CORD uses the model's own text branch \citep{hu2026cord} and RT-OPD tilts an audio teacher's distribution away from text-only predictions \citep{li2026reward}. To expose vocal delivery to a text teacher, X$^{3}$-OPD supplies training-time prosody captions \citep{fu2026x}, while ParaBridge prompts an audio-conditioned teacher branch to attend to paralinguistic cues \citep{wang2026parabridge}. In \snopd{}, the speech student writes the listening note that conditions the text teacher during distillation and reuses its own note at inference.

\paragraph{From vocal cues to replies.}
ParalinGPT predicts paralinguistic attributes before generating a spoken reply under supervised fine-tuning \citep{lin2024paralinguistics}, while StyleTalk pairs different deliveries of the same words with distinct responses \citep{lin-etal-2024-advancing}. GatedxLSTM combines speech and transcripts to recognise emotion in conversation \citep{li2025gatedxlstm}, and Audio Twin exposes local acoustic cues to a reasoning model through textual descriptions \citep{lu2026text}. On the evaluation side, EchoMind links cue recognition to reasoning and response generation \citep{zhou2026echomind}, whereas ARIA-Rubrics assesses perceptual grounding separately from answer consistency \citep{li2026beyond}. We isolate cue use by varying the teacher's input during distillation while supplying identical notes for each test item.

\section{Problem Formulation and Method}
\begin{figure*}[t]
    \centering
    \includegraphics[width=1\textwidth]{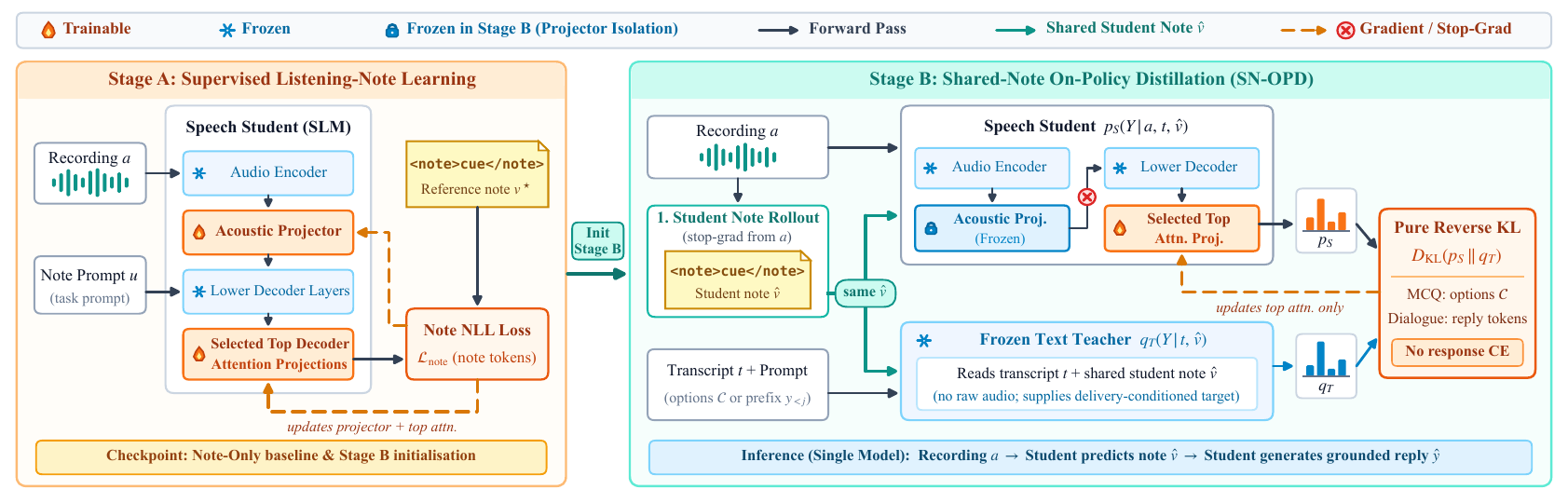}
    \caption{Overview of \snopd{}. In Stage~A, the speech student learns to describe vocal delivery in a listening note. In Stage~B, the student and the frozen text teacher read the same student-generated note. The acoustic projector is frozen, and the reverse KL loss updates only the selected decoder projections.}
    \label{fig:listening-note-distillation}
\end{figure*}

Figure~\ref{fig:listening-note-distillation} shows the two stages of \snopd{}, from supervised note generation to response distillation with the student's own note.

\subsection{Distillation from a Transcript-Only Teacher}

Let $A$ denote a recording, $T$ its transcript and $Y$ the student's
reply. We hold the task prompt fixed. For a recording $a$ with
transcript $t$, write $p_{a,t}$ for the student's reply distribution
and $q_t$ for the teacher's. The student can distinguish two
deliveries of the same words, while the teacher supplies the same
target for both. The expected reverse KL loss is
\begin{equation}
\label{eq:blind-objective}
\mathcal{L}_{\mathrm{blind}}
= \mathbb{E}_{A,T}\bigl[D_{\mathrm{KL}}(p_{A,T}\|q_T)\bigr].
\end{equation}

We draw $(A,T)$ from the data distribution and $Y$ from the student's conditional distribution $p_{A,T}$. For a given transcript $t$, the student's marginal reply distribution is $\bar{p}_t(y)=\mathbb{E}_{A\mid T=t}[p_{A,t}(y)]$. The derivation in Appendix~\ref{app:theory} gives
\begin{equation}
\label{eq:transcript-only-kl}
\mathcal{L}_{\mathrm{blind}}
= \mathbb{E}_T\bigl[D_{\mathrm{KL}}(\bar{p}_T\|q_T)\bigr]
+ I_S(Y;A\mid T).
\end{equation}
The first term aligns the student's marginal reply distribution with
the teacher's for each transcript. In this population identity, the
second term is the conditional mutual information under the student's
reply distribution, which penalises dependence on the recording
whenever the distribution admits multiple deliveries of the same words.
When a finite training set contains only one recording per transcript,
the empirical conditional distribution degenerates to a point mass;
even then, matching literal teacher targets on cue-sensitive utterances
updates shared decoder parameters against relying on acoustic cues.

If both models receive a listening note $V$ generated by the student,
the same decomposition applies with $(T,V)$ in place of $T$. The
remaining penalty is $I_S(Y;A\mid T,V)$. When the notes distinguish
two deliveries of the same words, the teacher can assign them
different reply distributions.

\subsection{Learning to Write Paralinguistic Listening Notes}
\label{sec:note-supervision}

In Stage~A, we train the student to describe the speaker's delivery
using annotations from EchoMind-Synthesis \citep{zhou2026echomind}.
On EchoMind-Human Level-2, the student greedily decodes a single vocal cue between \texttt{<note>} and \texttt{</note>}. On MMSU, it uses the same note format but selects among 21 candidate cues by first-token score. For open-ended EchoMind dialogue, the note records both the speaker's emotion and the vocal cue.

Let $v^\star=(v^\star_1,\ldots,v^\star_m)$ denote the reference note for recording $a$, and let $u$ denote the note-writing prompt. For Level-2, $u$ is a fixed listening instruction without the transcript. For open-ended dialogue, it also includes the transcript, the scenario and the roles of the speaker and listener. We minimise the reference note's negative log-likelihood,
\begin{equation}
\label{eq:note-supervision}
\mathcal{L}_{\mathrm{note}}
= -\sum_{j=1}^{m}
  \log p_S(v^\star_j \mid a,u,v^\star_{<j}),
\end{equation}
where $v^\star_{<j}$ denotes the reference tokens preceding position
$j$. Only the note tokens contribute to the loss. For
Qwen2.5-Omni-7B, we update the acoustic projector and the
self-attention projections in the top eight decoder layers.
This checkpoint serves as the note-only baseline and the shared Stage~B starting point per seed.

\subsection{On-Policy Distillation with Shared Listening Notes}
\label{sec:shared-note-distillation}

In Stage~B, the student generates a listening note $\hat{v}$ for the current recording. Both the student and the frozen text teacher, Qwen2.5-14B-Instruct, condition on $\hat{v}$ alongside the transcript and task prompt, while the student retains access to the audio. We freeze the acoustic projector to preserve the Stage~A mapping from encoder features to decoder inputs. Treating the discrete note $\hat{v}$ as a stop-gradient context, we apply the distillation loss only to the answer tokens and update the selected decoder projections. At inference, the student generates both the note and the answer.

\paragraph{Multiple-choice reasoning.}
For each training item, the student greedily decodes a listening note. Let $\mathcal{C}$ denote the set of valid answer options. We normalise the student and teacher logits over the option letters in $\mathcal{C}$ to obtain distributions $p$ and $q$, respectively. The exact reverse KL loss over the options is
\begin{equation}
\label{eq:shared-note-mcq}
\mathcal{L}_{\mathrm{choice}}
= \sum_{c\in\mathcal{C}} p(c)\log\frac{p(c)}{q(c)}.
\end{equation}
To isolate the effect of teacher input, we give the teacher the student's note, a fixed neutral note or no note. The student receives its own note in all three conditions. During Level-2 distillation, we replace an unclosed note with an empty note. Closure counts are in Appendix~\ref{app:level2-runs}.

\paragraph{Open-ended dialogue.}
Following generalised knowledge distillation \citep{agarwal2024policy}, our main dialogue setup mixes student rollouts with teacher-guided prefixes in equal proportion. On odd iterations, the student samples both its note and its reply at temperature $0.7$. On even iterations, it greedily decodes $\hat{v}$ while a precomputed teacher reply supplies the prefix trajectory (fallback rules in Appendix~\ref{app:training-protocols}). In Appendix~\ref{app:judge-sensitivity}, we also verify a strictly on-policy variant that uses student rollouts on every iteration without annotated-note prefixes or fallbacks.

At reply position $j$, both models condition on the student's decoded note $\hat{v}$ and the shared prefix $y_{<j}$, yielding next-token distributions $p_j$ and $q_j$. We minimise the mean reverse KL over the $L$ reply tokens,
\begin{equation}
\label{eq:shared-note-dialogue}
\mathcal{L}_{\mathrm{dialogue}}
= \frac{1}{L}\sum_{j=1}^{L} D_{\mathrm{KL}}(p_j\|q_j).
\end{equation}
Because several wordings can suit the same vocal cue, we align next-token distributions alone and omit any cross-entropy loss on a reference wording.

\section{Experiments}
\label{sec:experiments}

\subsection{Experimental Setup}
\label{sec:experimental-setup}

\paragraph{Students and teacher.}
We evaluate two speech students: the dense Qwen2.5-Omni-7B~\citep{Qwen2.5-Omni} and the mixture-of-experts Qwen3-Omni-30B-A3B-Instruct~\citep{xu2025qwen3}, which activates roughly 3B parameters per token out of 30B in total. Each starts from a checkpoint previously distilled on spoken reasoning tasks with transcript-only supervision. Both students therefore use fewer active parameters per token than our frozen dense text teacher, Qwen2.5-14B-Instruct.

\paragraph{Training data and evaluation.}

For both speech students, we draw Level-2 training examples from a pool of 2,585 annotated EchoMind-Synthesis utterances~\citep{zhou2026echomind}. Across five seeds, we evaluate the students on 600 EchoMind-Human Level-2 questions and transfer the same checkpoints to all 588 questions in six MMSU tasks covering prosody and speaker traits~\citep{wang2026mmsu}. On the 1,000 Big Bench Audio questions~\citep{srivastava2022beyond}, we evaluate selected 7B checkpoints with chain-of-thought prompting and the 30B checkpoints with direct scoring. The two note-trained 30B checkpoints use seed~42. For open-ended dialogue, we train separate 7B checkpoints across three seeds on 320 EchoMind-Synthesis examples. Gemini-3.1-Pro~\citep{team2023gemini} and Qwen3-30B-A3B-Instruct-2507 independently rate the replies to 300 EchoMind-Human recordings on a five-point scale.

\paragraph{Baselines and controls.}
We adapt the distillation baselines to the same EchoMind-Synthesis training pool for Level-2. For each architecture, we evaluate the original speech student and its checkpoint after X-OPD with a transcript-only teacher~\citep{cao2026x}. Our X$^{3}$-OPD adaptation~\citep{fu2026x} starts from the latter checkpoint. The frozen 14B text teacher receives the transcript and the annotated vocal cue. The student matches its answer distribution by minimising reverse KL and answers directly at test time.

On 7B, we also adapt CORD and ParaBridge. CORD~\citep{hu2026cord} uses the transcript-only branch of the X-OPD checkpoint as its teacher. Its reverse KL loss is weighted by student uncertainty and teacher--student disagreement, with a group-relative policy loss over four answer options sampled per item. In our cue-privileged adaptation of ParaBridge~\citep{wang2026parabridge}, which originally uses a label-free paralinguistic prompt, both branches hear the recording from the original 7B student while only the frozen teacher receives the annotated vocal cue. We also evaluate cascades in which emotion2vec+large~\citep{ma2024emotion2vec} supplies an emotion label to a 7B or 14B text model. Table~\ref{tab:level2-main} summarises the training budgets, including the 220-update and 460-update note-only controls.

\paragraph{Statistical analysis.}
We compare seed-matched runs using two-sided paired $t$-tests on seed accuracies, reporting unadjusted $p$-values unless Holm-corrected. For 95\% item-bootstrap confidence intervals (CIs), we average paired item-level differences across seeds and resample items 10,000 times with replacement.

\subsection{Multi-Step Paralinguistic Reasoning}
\label{sec:level2-reasoning}

We evaluate both students on the same 600 multiple-choice questions from EchoMind-Human Level-2~\citep{zhou2026echomind}. Table~\ref{tab:level2-main} compares end-to-end accuracy when each student generates its own note or answers directly, according to its training condition. Table~\ref{tab:level2-mechanism} examines how teacher input during training affects the student's use of a note supplied at test time.

\paragraph{End-to-end performance.}
With self-generated notes, \snopd{} outperforms the longer X$^{3}$-OPD baseline in all five seeds on both architectures. On 7B, accuracy rises from 65.87\% after Stage~A to 69.70\% after Stage~B. The 460-iteration X$^{3}$-OPD run scores 67.13\% with 230 reply updates versus 120 for \snopd{} ($+2.57$ points, $p=0.0014$), while extending note supervision alone to 460 updates gives 66.47\%. Matching total data exposure by training 7B X$^{3}$-OPD at batch size six for 1,560 examples seen yields $67.30\pm3.61$\% on Level-2 and $59.46\pm0.86$\% on MMSU. Starting from the shared Stage~A checkpoints and giving the Stage~B teacher the annotated cue instead of the student's note reaches $70.27\pm2.08$\% end-to-end and $78.10\pm1.44$\% on gold notes, matching \snopd{} without Stage~B cue labels ($p=0.61$; Appendix~\ref{app:level2-runs}).

On 30B, Stage~A alone reaches 73.87\%, already above both X$^{3}$-OPD runs in Table~\ref{tab:level2-main}. The full method reaches 74.13\% versus 71.93\% for the longer baseline ($+2.20$ points, $p=0.0015$), with most improvement over the 70.00\% X-OPD initialisation already present after Stage~A.

\begin{table*}[t]
\centering
\small
\setlength{\tabcolsep}{4pt}
\begin{tabular*}{\linewidth}{@{\extracolsep{\fill}}lrrrrrr@{}}
\toprule
& \multicolumn{4}{c}{Training budget}
& \multicolumn{2}{c}{Level-2 accuracy (\%)} \\
\cmidrule(lr){2-5}\cmidrule(l){6-7}
Method & Iterations & Note updates & Reply updates & Examples seen
       & 7B & 30B-A3B \\
\midrule
Original student
    & 0   & 0   & 0   & 0     & 62.50 & 69.83 \\
X-OPD initialisation
    & 0   & 0   & 0   & 0     & 62.17 & 70.00 \\
\midrule
CORD
    & 460 & 0   & 230 & 460   & $59.83 \pm 0.26$ & -- \\
ParaBridge
    & 460 & 0   & 230 & 460   & $66.60 \pm 1.84$ & -- \\
X$^{3}$-OPD
    & 240 & 0   & 120 & 240   & $65.30 \pm 3.28$ & $71.23 \pm 0.51$ \\
X$^{3}$-OPD
    & 460 & 0   & 230 & 460   & $67.13 \pm 0.99$ & $71.93 \pm 0.30$ \\
\midrule
Note supervision only
    & 220 & 220 & 0   & 1,320 & $65.87 \pm 0.69$ & $73.87 \pm 0.61$ \\
Note supervision only
    & 460 & 460 & 0   & 2,760 & $66.47 \pm 0.88$ & -- \\
\snopd{} (ours)
    & 460 & 220 & 120 & 1,560
    & \textbf{69.70}\(\,\pm\,0.84\)
    & \textbf{74.13}\(\,\pm\,0.74\) \\
\bottomrule
\end{tabular*}
\caption{End-to-end accuracy (\%) on 600 EchoMind-Human Level-2 questions (mean $\pm$ SD across five seeds). Budgets count task-specific training, including repeated presentations; bold marks the best score per student.}
\label{tab:level2-main}
\end{table*}

\paragraph{Does the teacher's access to the note matter?}
For each student and seed, we initialise Stage~B runs from the same Stage~A weights using the same training sequence and 120 reply updates. Alongside a transcript-only teacher, a fixed neutral-note teacher and our shared-note teacher, we test a shuffled-note teacher on 7B that receives a deranged permutation of the student's Stage~A notes across the 240 training items while the student retains its own note. Every online 7B note closed cleanly, and 30B required only three empty-note substitutions across 3,600 iterations, with zero gold-note fallbacks in Appendix~\ref{app:level2-runs}.

We first supply the same gold note to every variant at test time in Table~\ref{tab:level2-mechanism}. On 7B, Stage~A scores 75.30\%, whereas accuracy falls to 67.77\% with the transcript-only teacher, 64.80\% with the neutral-note teacher and 69.07\% with the shuffled-note teacher, which reaches $61.97\pm3.07$\% end-to-end in Table~\ref{tab:app-level2-seeds}. Sharing the utterance-matched note raises gold-note accuracy to 78.10\%, exceeding the transcript-only teacher by 10.33 points (95\% CI $[7.73,13.00]$) and the shuffled-note teacher by 9.03 points ($[6.50,11.50]$). Exposing the teacher to varied cue strings without item-level correspondence therefore brings no benefit.

On 30B, gold-note accuracy is 81.43\% after Stage~A and 81.37\% after \snopd{}. The transcript-only and neutral-note conditions score 80.53\% and 80.17\%, respectively. Sharing the note gives a 1.20-point advantage over the neutral condition (95\% item-bootstrap CI $[0.33, 2.10]$). On both students, the neutral condition has the lower mean of the two controls. Its prompt explicitly tells the teacher to use a neutral cue even when the recording conveys a different delivery, which may explain this ordering. The 14B teacher itself scores 82.67\% with gold notes, close to the 30B student's Stage~A score.

\begin{table*}[t]
\centering
\small
\setlength{\tabcolsep}{4pt}
\begin{tabular*}{\linewidth}{@{\extracolsep{\fill}}lrrrrrrrr@{}}
\toprule
& \multicolumn{4}{c}{Qwen2.5-Omni-7B}
& \multicolumn{4}{c}{Qwen3-Omni-30B-A3B-Instruct} \\
\cmidrule(lr){2-5}\cmidrule(l){6-9}
Test-time note
& Stage A & Blind & Neutral & Shared
& Stage A & Blind & Neutral & Shared \\
\midrule
Fixed Stage A note
    & 65.87 & 62.20 & 59.13 & \textbf{69.80}
    & 73.87 & 73.53 & 72.90 & \textbf{73.97} \\
Self-generated note
    & 65.87 & 62.10 & 59.33 & \textbf{69.70}
    & 73.87 & 73.60 & 72.93 & \textbf{74.13} \\
Shuffled Stage A note
    & 61.03 & 57.77 & 55.40 & \textbf{63.90}
    & 66.70 & 66.43 & 65.50 & \textbf{67.00} \\
Neutral note
    & 60.00 & 57.20 & 56.27 & \textbf{63.23}
    & 65.97 & 65.87 & 64.23 & \textbf{66.67} \\
Gold note
    & 75.30 & 67.77 & 64.80 & \textbf{78.10}
    & \textbf{81.43} & 80.53 & 80.17 & 81.37 \\
\midrule
Gold $-$ shuffled (pp)
    & 14.27 & 10.00 & 9.40 & 14.20
    & 14.73 & 14.10 & 14.67 & 14.37 \\
\bottomrule
\end{tabular*}
\caption{Mean Level-2 accuracy (\%) across five seeds from a shared Stage~A checkpoint. Blind, Neutral and Shared (\snopd{}) denote Stage~B teachers given no note, a neutral note or the student's note. Within each seed, all four columns receive identical test notes except in the self-generated row; bold marks each row's highest mean per student.}
\label{tab:level2-mechanism}
\end{table*}

On 7B, the gain also holds when the supplied notes are imperfect. With Stage~A predictions fixed across variants, \snopd{} reaches 69.80\%, exceeding Stage~A alone by 3.93 points (95\% CI $[1.87,6.07]$) and the transcript-only teacher by 7.60 points ($[5.03,10.13]$). The gold-note advantage over shuffled notes is 14.27 points before reply distillation and 14.20 points after \snopd{}. It falls to 10.00 points with the transcript-only teacher. On 30B, the corresponding advantage ranges from 14.10 to 14.73 points across all four conditions. The larger loss of sensitivity under transcript-only supervision is therefore specific to the 7B comparison.

\subsection{Zero-Shot Transfer to MMSU}
\label{sec:mmsu-transfer}

We evaluate the EchoMind checkpoints zero-shot on all 588 questions across six MMSU tasks~\citep{wang2026mmsu}: intonation, pauses, sound lengthening, stress, emotional context and sarcasm. Given only the recording and options, without transcripts or waveform timing features, the student places the highest-scoring cue among 21 candidates into a listening note before answering.

On 7B, note supervision alone and \snopd{} both reach 62.45\%. The X-OPD initialisation scores 59.35\%, and ParaBridge, the strongest 7B baseline without a test-time note, scores 60.10\%. Both note-trained systems outperform all five 7B baselines in seed-level tests, with Holm-adjusted $p<0.020$ for Stage~A and $p<0.004$ for \snopd{}. The mean change after Stage~B is 0.00 percentage points (95\% item-bootstrap CI $[-1.87,1.84]$). The two checkpoints select the same cue on 86.29\% of items on average.

The 30B results in Table~\ref{tab:mmsu-transfer} show a similar pattern. Note supervision alone reaches 69.25\%, and \snopd{} reaches 69.42\%, compared with 67.62\% for X$^{3}$-OPD. The advantage of \snopd{} over X$^{3}$-OPD is 1.80 points (95\% item-bootstrap CI $[0.24,3.40]$). The change from Stage~A to Stage~B is 0.17 points ($[-0.34,0.71]$).

\begin{table}[t]
\centering
\small
\setlength{\tabcolsep}{3pt}
\begin{tabular*}{\linewidth}{@{\extracolsep{\fill}}lrr@{}}
\toprule
Method & 7B & 30B-A3B \\
\midrule
Original student
    & 59.52 & 68.37 \\
X-OPD initialisation
    & 59.35 & 68.20 \\
CORD
    & $59.66 \pm 0.63$ & -- \\
ParaBridge
    & $60.10 \pm 0.39$ & -- \\
X$^{3}$-OPD
    & $59.46 \pm 0.79$ & $67.62 \pm 0.26$ \\
\midrule
Note supervision only
    & \textbf{62.45}\(\,\pm\,1.15\)
    & \(69.25 \pm 0.33\) \\
\snopd{} (ours)
    & \textbf{62.45}\(\,\pm\,0.59\)
    & \textbf{69.42}\(\,\pm\,0.58\) \\
\bottomrule
\end{tabular*}
\caption{Zero-shot accuracy (\%) across 588 questions in six MMSU tasks (mean $\pm$ SD over five seeds; bold marks column best, including ties).}
\label{tab:mmsu-transfer}
\end{table}

On 7B, the clearest transfer gain is in emotional context reasoning. Accuracy rises from 29.1\% at the X-OPD initialisation to 49.3\% after note supervision and 51.5\% with \snopd{}. On sound lengthening, the same checkpoints score 98.8\%, 95.5\% and 94.3\%, respectively (all six tasks in Appendix~\ref{app:mmsu-details}). Overall, the MMSU gain is largely present after Stage~A on both architectures. The clearest additional benefit of Stage~B appears in 7B multi-step reasoning, where accuracy improves even when the supplied cue is held fixed.

\subsection{Open-Ended Empathetic Dialogue}
\label{sec:open-dialogue}

We next test whether listening notes help a student formulate its own reply. We train Qwen2.5-Omni-7B on 320 dialogue cases from EchoMind-Synthesis and evaluate it on 300 recordings from the EchoMind-Human dialogue task \citep{zhou2026echomind}. We exclude training cases that share a case identifier or transcript with the evaluation set. Given the recording, transcript and context, the student replies in the listener's role after noting the speaker's emotion and vocal cue.

Two text judges, Gemini-3.1-Pro and Qwen3-30B-A3B-Instruct-2507, independently score each reply. They receive the dialogue context, transcript, annotated vocal cue and emotion, and reference replies that anchor the scale (judge prompts in Appendix~\ref{app:judge-prompts}).  Each judge rates how well the reply addresses the vocal cue and how appropriate it is in the conversation. We average the two ratings to obtain an overall score from 1 to 5.

\begin{table}[t]
\centering
\small
\setlength{\tabcolsep}{3pt}
\begin{tabular*}{\linewidth}{@{\extracolsep{\fill}}lrr@{}}
\toprule
System & Gemini judge & Qwen judge \\
\midrule
Original student
    & 2.908 & 3.482 \\
X-OPD initialisation
    & 2.890 & 3.554 \\
ParaBridge
    & \(2.886 \pm 0.008\) & \(3.541 \pm 0.009\) \\
X$^{3}$-OPD
    & \(2.946 \pm 0.009\)
    & \textbf{3.708}\(\,\pm\,0.010\) \\
Emotion cascade (7B)
    & 2.957 & 3.533 \\
\midrule
Note supervision only
    & \textbf{2.977}\(\,\pm\,0.013\)
    & \(3.599 \pm 0.016\) \\
\snopd{} (ours)
    & \underline{2.968}\(\,\pm\,0.008\)
    & \underline{3.685}\(\,\pm\,0.027\) \\
Earlier dialogue setup
    & \(2.684 \pm 0.035\)
    & \underline{3.685}\(\,\pm\,0.027\) \\
\midrule
Emotion cascade (14B)
    & 3.173 & 3.848 \\
\bottomrule
\end{tabular*}
\caption{Reply quality on 300 EchoMind-Human dialogue items (mean $\pm$ SD over three seeds). Cascades pass emotion2vec+large labels to a 7B or 14B text model. Bold and underlining mark the top two 7B means per column; under Qwen, \snopd{} ($3.6846$) and the earlier setup ($3.6853$) round to the same three-decimal value in Table~\ref{tab:app-dialogue-dimensions}.}
\label{tab:open-dialogue}
\end{table}

Both judges rate replies from the 7B \snopd{} student above those from X-OPD, ParaBridge and the matched 7B emotion cascade (Table~\ref{tab:open-dialogue}). Relative to X-OPD, the gain is 0.078 points under Gemini (95\% CI $[0.017, 0.142]$) and 0.130 under Qwen ($[0.073, 0.191]$), while differences against privileged-caption X$^{3}$-OPD include zero under both judges. Across all evaluated systems, the emotion2vec+large cascade with a 14B text generator achieves the highest mean dialogue ratings under both judges, reflecting its twice-larger language generator; however, the same cascade reaches only 65.33\% on Level-2 where non-emotional cues govern the answer, compared with 69.70\% for 7B \snopd{}.

The judges differ on Stage~B. Qwen rates shared-note distillation 0.086 points above note supervision alone (95\% CI $[0.036, 0.137]$), whereas Gemini estimates $-0.008$ ($[-0.076, 0.058]$). In a blinded listening check on 50 stratified recordings where two independent listeners heard the original audio without cue labels, \snopd{} was preferred over Stage~A on 21 items versus 4, with 25 ties ($p=0.0009$; Table~\ref{tab:app-blind-listening}). Strictly on-policy Stage~B rollouts without annotated-note prefixes or fallbacks also reach $3.696\pm0.039$ under Qwen, with all 720 online notes closing cleanly in Appendix~\ref{app:judge-sensitivity}.

\begin{figure*}[t]
    \centering
    \includegraphics[width=0.75\textwidth]{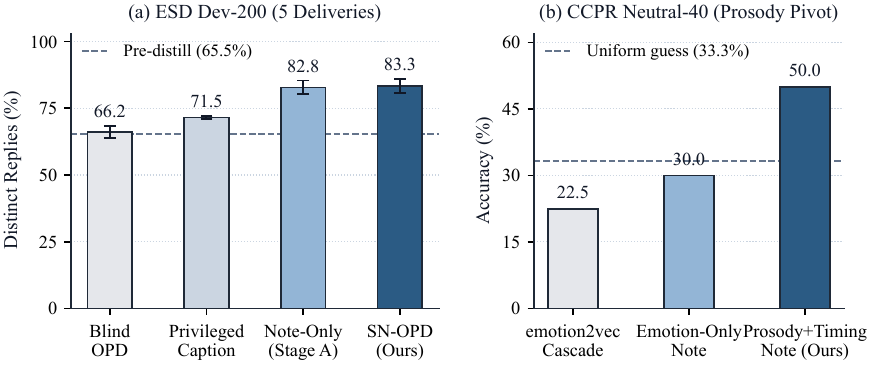}
    \caption{Reply variation and response selection on the Emotional Speech Dataset (ESD). Left: the proportion of distinct replies across five emotional deliveries, averaged over 40 speaker--utterance pairs. Whiskers show one standard deviation across three training seeds. Right: accuracy on 40 neutral recordings from our Context-Coupled Pragmatic Response (CCPR) diagnostic. The two note conditions use the same 7B checkpoint with different notes and corresponding response prompts.}
    \label{fig:delivery-and-timing}
\end{figure*}
\section{Analysis}
\label{sec:analysis}

Figure~\ref{fig:delivery-and-timing} examines two ways in which vocal delivery can affect a reply. In the first experiment, the same speaker reads the same words with five different emotions. In the second, all recordings carry a neutral emotion label, but the appropriate response depends on whether the speaker sounds hurried, hesitant or fluent.

\paragraph{How much does a reply change with delivery?}
The Emotional Speech Dataset provides parallel recordings in which both the speaker and the words are held fixed \citep{zhou2021seen}. Across five emotional readings of each utterance, the 7B student produces an average of 3.31 distinct replies (66.2\%) after transcript-only dialogue distillation and 3.58 (71.5\%) after privileged-caption X$^{3}$-OPD. Note supervision alone raises this to 4.14 (82.8\%), close to the 4.17 (83.3\%) obtained with shared-note distillation. Most of the increase in wording diversity is therefore already present once the student has learnt to describe the speaker's emotion.

A separate five-choice experiment shows how strongly the training target can constrain response selection. When the student is trained against a fixed teacher distribution for each language, its answer distribution barely varies across emotional readings. After normalising the five answer logits within each recording, the estimated conditional mutual information is 0.0011 nats across three seeds. A separately trained joint listening-note checkpoint yields 0.3044 nats under the same evaluation (estimator details in Appendix~\ref{app:esd-delivery}). The open-ended results in Figure~\ref{fig:delivery-and-timing} show why the distinction matters: a student can still produce varied wording even when a fixed set of reply choices reveals little sensitivity to delivery.

\paragraph{What does timing add when emotion is held fixed?}
We construct the Context-Coupled Pragmatic Response diagnostic from ESD recordings. On its 40 neutral items, an acoustic rule assigns one of three actions: expedite the request, offer help or proceed as usual (labelling rules in Appendix~\ref{app:ccpr}). The two emotion2vec+large cascades each select the designated action on 9 items. A 7B student given its predicted emotion selects it on 12. With a timing-enriched note and a prompt that directs attention to timing, the same checkpoint selects it on 20. The timing-enriched condition therefore gains eight correct choices on 40 neutral recordings. This comparison measures the joint effect of the richer note and the instruction to attend to timing.

\paragraph{A second student and general reasoning.}
On 640 held-out ESD questions, a single-stage variant that jointly trains note prediction and reply selection brings Qwen3-Omni-30B-A3B-Instruct from 34.7\% at its X-OPD initialisation to $48.0\pm1.3$\% across three seeds (Appendix~\ref{app:esd-30b}). We also assess general reasoning on 1,000 Big Bench Audio questions. With chain-of-thought prompting, the original 7B student answers 532 correctly and the X-OPD initialisation answers 613. A separately evaluated note-supervised checkpoint and a single-stage joint checkpoint each answer 614 correctly. Under direct scoring, the original 30B student answers 580 questions correctly and its X-OPD initialisation answers 567. The seed~42 Stage~A and \snopd{} checkpoints answer 575 and 573 correctly, respectively (Appendix~\ref{app:reasoning-retention}).

\section{Conclusion}

A transcript-only teacher can erode a speech model's ability to use a vocal cue it already recognises. On EchoMind-Human Level-2 with identical gold notes, 120 updates with a transcript-only or shuffled-note teacher reduced 7B accuracy from 75.3\% after Stage~A to 67.8\% and 69.1\%, whereas sharing the student's own note raised it to 78.1\%. Separating Stage~A from Stage~B clarifies where each stage contributes: Stage~B substantially improves 7B end-to-end reasoning on Level-2 (65.9\% to 69.7\%), whereas 30B Level-2 (73.9\% to 74.1\%) and zero-shot MMSU transfer are largely established during Stage~A note learning, and the two dialogue judges differ on whether Stage~B adds further gains over Stage~A despite both rating 7B \snopd{} above X-OPD. Overall, learning to write listening notes transfers paralinguistic awareness across tasks, while sharing utterance-matched notes during distillation preserves and sharpens cue use when choosing a reply.

\clearpage
\section*{Limitations}

The text teacher has access to vocal delivery only through the student's listening note. If two recordings yield the same transcript and note, the teacher receives the same evidence even when the speakers sound different. This constraint is particularly clear on MMSU, where the student selects a single cue from a fixed inventory of 21. On EchoMind-Human, supplying a gold note lets us test how well a student uses an identified cue. The clearest gain from Stage~B over note supervision alone occurs on EchoMind-Human Level-2 with the 7B student. Whether this gain extends to multi-step response selection on an independently constructed benchmark remains open.

Our open-ended dialogue evaluation covers single-turn replies from the 7B student. Two text-based judges rate each reply using the dialogue context, transcript and annotated vocal cue. Their ratings therefore depend on how well the annotation captures what a listener hears. While our blinded two-listener check on 50 recordings supports Stage~B when listeners hear a clear difference, a larger panel of external listeners across all systems would provide a broader human assessment.

\section*{Ethical Considerations}

We use previously released speech datasets for research. EchoMind is distributed under CC BY-NC-SA 4.0, and the Emotional Speech Dataset is available for research use. For the EchoMind dialogue evaluation, we sent the external Gemini judge only text, including the dialogue context, transcript, cue annotations, reference replies and candidate reply. Finally, a listening note is an uncertain, model-generated interpretation of vocal delivery rather than a direct measurement of internal state; it can misread a speaker's emotional state or intent across accents, speaking styles or recording conditions, and should not be treated as ground truth in sensitive settings.

\bibliography{custom}

\clearpage
\appendix

\section{Training Protocols and Level-2 Results}
\label{app:training-protocols}

\subsection{Data and model configuration}

\paragraph{EchoMind-Human Level-2.}
We select 600 multiple-choice questions from the human reasoning split of EchoMind \citep{zhou2026echomind}. We shuffle the questions within each task using seed 42, then draw one question per task in turn until the evaluation set is complete. All students answer the same questions. To construct the training pool, we exclude EchoMind-Synthesis items whose source case identifier or normalised transcript occurs in the human reasoning split. Transcript normalisation removes surrounding whitespace and converts the text to lower case. The resulting pool contains 2,585 training items. We derive the reference listening note from the annotated vocal cue associated with each recording.

\paragraph{Students and teacher.}
The 7B student starts from the Qwen2.5-Omni-7B checkpoint obtained after 4,000 updates of transcript-based X-OPD. During Stage~A, we update its acoustic projector and the query, key, value and output projections of decoder layers 20--27. The 30B student starts from its own X-OPD checkpoint at update 4,200. Its Stage~A parameters comprise the acoustic projector, the final layer normalisation of the audio encoder, and the query, value and output projections of decoder layers 44--47. This gives 75,568,896 trainable parameters in the 30B configuration. Layer indices are zero-based. During Stage~B, we freeze the acoustic parameters and update the selected decoder projections. Qwen2.5-14B-Instruct supplies the text-teacher distributions.

\paragraph{Optimisation.}
Table~\ref{tab:app-training-budgets} gives the budget for each stage. An example presentation counts one use of a training item, including repeated uses. For 30B Level-2 note supervision, we accumulate three minibatches of two examples to obtain an effective batch size of six. We use AdamW with weight decay 0.01 and clip the gradient norm at 1.0. The three Level-2 teacher conditions start from the same Stage~A weights within each seed and use the same sequence of Stage~B examples.

\begin{table*}[t]
    \centering
    \small
    \begin{tabular*}{\textwidth}{@{\extracolsep{\fill}}llrrrr@{}}
        \toprule
        Student and task & Training stage & Updates &
        Examples per update & Presentations & Learning rate \\
        \midrule
        7B, Level-2  & A: note supervision & 220 & 6 & 1,320 & $2.5 \times 10^{-5}$ \\
                     & B: reply distillation & 120 & 2 & 240 & $2.0 \times 10^{-5}$ \\
        30B, Level-2 & A: note supervision & 220 & 6 & 1,320 & $2.0 \times 10^{-5}$ \\
                     & B: reply distillation & 120 & 2 & 240 & $1.5 \times 10^{-5}$ \\
        7B, dialogue & A: note supervision & 160 & 4 & 640 & $2.2 \times 10^{-5}$ \\
                     & B: reply distillation & 60 & 4 & 240 & $1.4 \times 10^{-5}$ \\
        \bottomrule
    \end{tabular*}
    \caption{Training budgets for the two-stage experiments. Each Stage~B
    iteration processes one example. Level-2 therefore uses 240 online
    iterations for 120 optimiser updates, and dialogue uses 240 iterations
    for 60 updates.}
    \label{tab:app-training-budgets}
\end{table*}

\paragraph{Level-2 controls.}
The extended 7B note-only control receives 460 note updates and 2,760 example presentations. The standard direct distillation baselines process one example per iteration and accumulate gradients over two examples, yielding 120 and 230 reply updates for the 240- and 460-iteration schedules. To match total example presentations on 7B, we also train X$^{3}$-OPD with batch size six for 260 updates (1,560 presentations) and 340 updates (2,040 presentations). In addition, we evaluate a privileged-note Stage~B upper bound that starts from the shared 220-update Stage~A checkpoint within each seed: the student still decodes and conditions on its own note, whereas the 14B teacher receives the annotated cue. In the CORD baseline, the student's own text branch supplies the teacher distribution, and the sequence objective uses four sampled answers per item. ParaBridge starts from the original speech student and uses an audio-conditioned teacher branch prompted with the annotated cue.

\paragraph{Teacher targets for the 30B student.}
For each Level-2 training item, we cache the 14B teacher's answer distribution for each canonical note. We first look up the note generated by the student. If its wording differs from the cached forms, we match the cue against the candidate strings by substring. An unmatched non-empty note uses the neutral target. An empty note uses the empty-note target when available and the neutral target otherwise. The student receives its own decoded note in each case. This lookup uses no annotated training cue to resolve a missing entry.

\paragraph{Open-ended dialogue.}
We train separate 7B checkpoints on 320 EchoMind-Synthesis dialogue cases and evaluate them on 300 EchoMind-Human recordings. We exclude training cases that share a case identifier or normalised transcript with the evaluation set. We use seeds 42--44. On alternate Stage~B iterations, the student samples a note and reply at temperature 0.7. On the remaining iterations, it greedily decodes a note and uses a previously prepared reference reply to supply the response prefixes. We prepare these replies with the text teacher using the annotated note and retain the dataset reply if the generated reference is shorter than 12 characters. During dialogue training, an unclosed note falls back to the annotated note, and a sampled reply shorter than 12 characters falls back to the prepared reference. The response loss is reverse KL on the reply tokens. In this mixed-prefix setup, all 300 test notes closed in every seed for both Stage~A and \snopd{}. Appendix~\ref{app:judge-sensitivity} audits two Stage~B variants that remove all annotated-note prefixes and fallbacks.

\subsection{Per-seed Level-2 results and note interventions}
\label{app:level2-runs}

Table~\ref{tab:app-level2-seeds} gives the number of correctly answered questions for each seed. On 7B, the original \snopd{} run trained Stage~A and Stage~B sequentially in one process, whereas the audited run reloads the cached Stage~A checkpoint, resets the random seed before Stage~B across all Table~\ref{tab:level2-mechanism} conditions and replaces any unclosed note with an empty tag; per-seed differences reflect the reset generator state and non-deterministic \texttt{bfloat16} kernels. Across the audited 7B runs, all 1,200 online notes closed in each of the three teacher conditions and in the privileged-note Stage~B control, where the student's decoded note matched the annotated cue on 65.17\% of Stage~B iterations. All 600 test notes also closed in every seed. On 30B, one online note in each teacher condition failed to close at seed~46 and was replaced with an empty note, giving three empty-note substitutions in 3,600 iterations and zero substitutions with an annotated note.

\begin{table*}[t]
\centering
\small
\begin{tabular*}{\textwidth}{@{\extracolsep{\fill}}lrrrrrr@{}}
\toprule
Training condition & Seed 42 & Seed 43 & Seed 44 & Seed 45
                   & Seed 46 & Accuracy (\%) \\
\midrule
\multicolumn{7}{@{}l}{\textit{Qwen2.5-Omni-7B}} \\
CORD, 460 iterations
    & 360 & 358 & 357 & 361 & 359 & $59.83 \pm 0.26$ \\
ParaBridge, 460 iterations
    & 382 & 397 & 407 & 410 & 402 & $66.60 \pm 1.84$ \\
X$^{3}$-OPD, 240 iterations
    & 413 & 409 & 369 & 393 & 375 & $65.30 \pm 3.28$ \\
X$^{3}$-OPD, 460 iterations
    & 399 & 407 & 400 & 397 & 411 & $67.13 \pm 0.99$ \\
    X$^{3}$-OPD, 260 updates (batch size 6, 1,560 seen)
    & 410 & 370 & 403 & 406 & 430 & $67.30 \pm 3.61$ \\
X$^{3}$-OPD, 340 updates (batch size 6, 2,040 seen)
    & 426 & 397 & 394 & 407 & 438 & $68.73 \pm 3.17$ \\
    
Note supervision only, 220 updates
    & 400 & 396 & 392 & 390 & 398 & $65.87 \pm 0.69$ \\
Note supervision only, 460 updates
    & 395 & 393 & 406 & 398 & 402 & $66.47 \pm 0.88$ \\
Transcript-only teacher
    & 385 & 374 & 362 & 369 & 373 & $62.10 \pm 1.40$ \\
Neutral-note teacher
    & 355 & 352 & 344 & 361 & 368 & $59.33 \pm 1.51$ \\
Shuffled-note teacher
    & 343 & 386 & 364 & 380 & 386 & $61.97 \pm 3.07$ \\
\snopd{}, original run
    & 405 & 425 & 412 & 414 & 428 & $69.47 \pm 1.59$ \\
\snopd{}, audited run
    & 419 & 419 & 411 & 417 & 425 & $69.70 \pm 0.84$ \\
Privileged-note teacher (from Stage~A)
    & 424 & 442 & 418 & 413 & 411 & $70.27 \pm 2.08$ \\   
\midrule
\multicolumn{7}{@{}l}{\textit{Qwen3-Omni-30B-A3B-Instruct}} \\
X$^{3}$-OPD, 240 iterations
    & 431 & 429 & 423 & 428 & 426 & $71.23 \pm 0.51$ \\
X$^{3}$-OPD, 460 iterations
    & 431 & 432 & 429 & 432 & 434 & $71.93 \pm 0.30$ \\
Note supervision only, 220 updates
    & 442 & 448 & 444 & 444 & 438 & $73.87 \pm 0.61$ \\
Transcript-only teacher
    & 438 & 448 & 440 & 445 & 437 & $73.60 \pm 0.79$ \\
Neutral-note teacher
    & 433 & 439 & 438 & 441 & 437 & $72.93 \pm 0.49$ \\
\snopd{}
    & 447 & 445 & 438 & 450 & 444 & $74.13 \pm 0.74$ \\
\bottomrule
\end{tabular*}
\caption{End-to-end results on the same 600 EchoMind-Human Level-2
questions. Seed columns give correct-answer counts. The final column
gives the mean and sample standard deviation of accuracy across five
training seeds. Table~\ref{tab:level2-main} reports the audited
7B result.}
\label{tab:app-level2-seeds}
\end{table*}

\paragraph{Fixed-note comparisons.}
For each architecture and seed, we cache one Stage~A note per test item and supply that note to every training condition. The shuffled control uses a common permutation with no fixed item indices. Items may still share the same cue string. The gold condition supplies the annotated note for each item. Table~\ref{tab:app-level2-paired} gives the paired differences underlying the fixed-note comparisons in Table~\ref{tab:level2-mechanism}.

\begin{table*}[t]
\centering
\small
\begin{tabular*}{\textwidth}{@{\extracolsep{\fill}}lrr@{}}
\toprule
Comparison & Fixed Stage~A note & Gold note \\
\midrule
\multicolumn{3}{@{}l}{\textit{Qwen2.5-Omni-7B}} \\
Shared minus note supervision only
    & $+3.93\ [1.87,\,6.07]$ & $+2.80\ [0.60,\,5.10]$ \\
Shared minus transcript-only teacher
    & $+7.60\ [5.03,\,10.13]$ & $+10.33\ [7.73,\,13.00]$ \\
Shared minus neutral-note teacher
    & $+10.67\ [8.00,\,13.33]$ & $+13.30\ [10.53,\,16.13]$ \\
Shared minus shuffled-note teacher
    & $+7.83\ [5.50,\,10.27]$ & $+9.03\ [6.50,\,11.50]$ \\   
\midrule
\multicolumn{3}{@{}l}{\textit{Qwen3-Omni-30B-A3B-Instruct}} \\
Shared minus note supervision only
    & $+0.10\ [-0.20,\,0.43]$ & $-0.07\ [-0.53,\,0.40]$ \\
Shared minus transcript-only teacher
    & $+0.43\ [-0.10,\,1.00]$ & $+0.83\ [0.27,\,1.47]$ \\
Shared minus neutral-note teacher
    & $+1.07\ [0.17,\,1.97]$ & $+1.20\ [0.33,\,2.10]$ \\
\bottomrule
\end{tabular*}
\caption{Accuracy differences within each student architecture, in
percentage points. Shared denotes \snopd{}. Brackets give 95\%
paired bootstrap intervals. For each item, we average the difference
in correctness across seeds and then resample the 600 items with
replacement 10,000 times.}
\label{tab:app-level2-paired}
\end{table*}

\section{Teacher Conditioning and the Reverse-KL Objective}
\label{app:theory}

\subsection{Transcript-only supervision}

Let $(A,T)$ follow the data distribution, and draw the reply $Y$ from
the student's conditional distribution $p_{A,T}$. Here $T$ includes
the transcript and any other textual context held fixed across the
two models, such as a question and its answer options. Write $q_t$
for the text teacher's distribution and define
\begin{equation}
    \bar p_t(y)
    = \mathbb{E}_{A\mid T=t}\!\left[p_{A,t}(y)\right].
\end{equation}
Assume the teacher assigns positive probability wherever the student
does. Inserting the student marginal into the log ratio gives
\begin{equation}
    \log\frac{p_{A,T}(Y)}{q_T(Y)}
    =
    \log\frac{p_{A,T}(Y)}{\bar p_T(Y)}
    +
    \log\frac{\bar p_T(Y)}{q_T(Y)}.
\end{equation}
The expectation of the first term is the conditional mutual information
under the student-induced joint distribution. In the second term,
averaging over recordings at a fixed transcript leaves $Y$ distributed
according to $\bar p_T$. Hence
\begin{equation}
\begin{aligned}
    &\mathbb{E}_{A,T}
      D_{\mathrm{KL}}\!\left(p_{A,T}\,\|\,q_T\right) \\
    &\quad= I_S(Y;A\mid T) +
      \mathbb{E}_{T}
      D_{\mathrm{KL}}\!\left(\bar p_T\,\|\,q_T\right).
\end{aligned}
\label{eq:app-blind-kl}
\end{equation}
The information term measures any dependence of the student's reply on
the recording beyond the shared text. Its relevance to paralinguistic
reasoning depends on whether this dependence helps select an appropriate
reply. For a token-level loss, the same argument applies at each scored
position with the common response prefix included in the conditioning
context. This also covers positions evaluated along a supplied reference
prefix. When a finite training corpus contains only one recording per transcript, the empirical conditional distribution reduces to a point mass, and transcript-only supervision instead acts across utterances through shared decoder parameters.

\subsection{Conditioning on a shared listening note}

Let $V$ be the student's note and let both models condition on it.
Applying Equation~\ref{eq:app-blind-kl} with $(T,V)$ as the shared
context yields a residual information term $I_S(Y;A\mid T,V)$.
Under the same joint distribution, the chain rule gives
\begin{equation}
\begin{aligned}
  & I_S(Y;A\mid T,V) = I_S(Y;A\mid T) \\
  & \quad {}- I_S(Y;V\mid T) + I_S(Y;V\mid A,T).
\end{aligned}
\end{equation}

For a fixed student with a greedily decoded note, $V$ is a deterministic function of its inputs and the last term vanishes, whereas under temperature sampling that conditional term need not be zero. During Stage~B, gradients are not backpropagated through $V$, although updating the top decoder projections can still shift subsequent note predictions. The teacher can then
condition on the part of the reply-relevant acoustic information conveyed
by the note. The identity compares quantities under one joint distribution.
The change between two trained students is an empirical question addressed
by the fixed-note comparisons in Appendix~\ref{app:level2-runs}.

\subsection{When marginal recalibration preserves cue associations}

Fix a transcript $t$. Suppose we wish to match a teacher reply marginal
$q_t(y)$ while preserving both the cue frequencies $\rho_t(c)$ and the
original student's posterior association $r_0(c\mid y,t)$. The desired
reply marginal and posterior determine the joint distribution
\begin{equation}
    J_t(c,y)=q_t(y)\,r_0(c\mid y,t).
\end{equation}
Summing over $y$ shows that its cue marginal agrees with $\rho_t$ if
and only if
\begin{equation}
    \sum_y q_t(y)\,r_0(c\mid y,t)=\rho_t(c)
    \quad\text{for every }c.
\end{equation}
This condition is sufficient because $J_t$ then has both prescribed
marginals and the specified posterior wherever $q_t(y)>0$. When the reply and cue sets have equal cardinality and the posterior matrix $r_0(c\mid y,t)$ has full rank, the unique solution is the original student marginal $q_t=p_0(\cdot\mid t)$, leaving no non-trivial marginal recalibration that preserves both quantities.
In a separate five-choice ESD experiment, interpolation between model
weights, Sinkhorn projection and replay anchored to the original student
yielded 26.3\%, 25.6\% and 25.3\% reply accuracy, respectively, on the
640-item test set.

\subsection{Note sampling and acoustic updates}

We examine note sampling in a single-stage ESD training variant using
three seeds. In the protected condition, the reply loss updates the
selected decoder parameters. The alternative also allows reply gradients
to reach the acoustic parameters and introduces a sampled-note policy
term and an auxiliary term on the emotion logits. With greedy notes,
mean reply accuracy is 41.9\% in the protected condition and 42.2\%
in the alternative. At a note-sampling temperature of 1.0, the
corresponding reply accuracies are 42.1\% and 39.0\%. Note accuracy
at this temperature is $54.7\pm3.0$\% and $47.3\pm1.8$\%,
respectively. The comparison measures the combined effect of these
changes to the training objective and gradient path.

\section{Responses to Different Deliveries of the Same Utterance}
\label{app:esd-delivery}

The ESD development set contains 40 speaker--utterance pairs, each
recorded with five emotional deliveries \citep{zhou2021seen}. Within
each group, the words and speaker are fixed. We use this design for two
experiments. The first measures changes in a distribution over five
candidate replies. The second measures variation in freely generated
replies from separately trained checkpoints.

\subsection{Conditional mutual information for five-way selection}

Let $p_{gj}$ be the distribution over the five reply options for
delivery $j$ in group $g$. We give the five deliveries equal weight.
Writing $\bar p_g$ for their mean distribution, our estimate in nats is
\begin{equation}
    \widehat I
    = \frac{1}{40}\sum_{g=1}^{40}
      \frac{1}{5}\sum_{j=1}^{5}
      D_{\mathrm{KL}}(p_{gj}\,\|\,\bar p_g).
\end{equation}
The raw estimate uses the softmax of the five answer logits. For the
normalised estimate, we centre these logits within each recording and
divide by their sample standard deviation plus $10^{-6}$ before
applying softmax. This reduces the influence of differences in logit
scale across checkpoints.

\begin{table}[t]
    \centering
    \small
    \begin{tabular*}{\linewidth}{@{\extracolsep{\fill}}lrr@{}}
        \toprule
        Training condition & Raw & Normalised \\
        \midrule
        Original 7B student       & 0.4334 & 0.2695 \\
        X-OPD initialisation      & 0.5035 & 0.2670 \\
        Fixed target per language & 0.0000 & 0.0011 \\
        Privileged-caption OPD    & 0.2040 & --     \\
        Joint note training       & 0.8563 & 0.3044 \\
        \bottomrule
    \end{tabular*}
    \caption{Estimated conditional mutual information on ESD.
    The fixed-target row averages three training seeds. The joint
    note result is from one checkpoint. The raw value displayed as
    zero is rounded to four decimal places.}
    \label{tab:app-esd-mi}
\end{table}

In the fixed-target stress test, all training examples in one language
share a cached teacher distribution over the five replies. This is a
stronger restriction than using a teacher that can respond to each
transcript individually. The very small normalised estimate in
Table~\ref{tab:app-esd-mi} characterises this particular training
condition.

\subsection{Variation in freely generated replies}

For open generation, the training pool contains 560 dialogue examples.
The note-supervised checkpoint receives 120 note updates with a batch
size of four. Shared-note training adds 120 single-example iterations,
accumulating gradients over two examples per update. The 14B teacher
provides reply prefixes for token-level distillation. These ESD
checkpoints are separate from those evaluated on EchoMind-Human dialogue.

For each speaker--utterance pair, we convert the five replies to lower
case, strip surrounding whitespace and count distinct strings. We divide
by five and average over the 40 groups. Thus, two differently worded
replies can count as distinct even if they convey the same response.
Table~\ref{tab:app-esd-replies} also reports word-set Jaccard distance
and normalised token edit distance, averaged over all ten pairs of
replies in each group.

\begin{table*}[t]
    \centering
    \small
    \begin{tabular*}{\textwidth}{@{\extracolsep{\fill}}lrrrrr@{}}
        \toprule
        & Distinct replies & Jaccard & Edit &
        \multicolumn{2}{c}{Emotion appropriateness (1--5)} \\
        \cmidrule(l){5-6}
        Training condition & (\%) & distance & distance & Qwen & Llama \\
        \midrule
        Original 7B student       & 65.50 & 0.419 & 0.413 & 3.061 & 3.069 \\
        X-OPD initialisation      & 68.50 & 0.424 & 0.435 & 3.221 & 3.159 \\
        Transcript-only teacher   & $66.17\pm2.25$ & 0.381 & 0.391 & 3.264 & 3.256 \\
        Privileged-caption OPD    & $71.50\pm0.50$ & 0.405 & 0.408 & 3.297 & 3.315 \\
        Note supervision only     & $82.83\pm2.57$ & 0.579 & 0.595 & 3.098 & 3.082 \\
        Shared-note teacher       & $83.33\pm2.75$ & 0.576 & 0.605 & 3.130 & 3.264 \\
        \bottomrule
    \end{tabular*}
    \caption{Free generation on the 200 ESD development recordings.
    Variation after $\pm$ is one standard deviation across three training
    seeds. The last two columns score how well the reply fits the
    speaker's emotion and words.}
    \label{tab:app-esd-replies}
\end{table*}

Note supervision alone raises the mean number of distinct replies per
group from 3.31 for the transcript-only teacher to 4.14. Shared-note
distillation gives 4.17. Privileged-caption OPD receives the highest
mean appropriateness score from both judges, illustrating why wording
diversity and appropriateness warrant separate measures.

\section{Additional Evaluation Results}
\label{app:additional-results}

\subsection{Construction and Evaluation of the CCPR Diagnostic}
\label{app:ccpr}

We construct the Context-Coupled Pragmatic Response (CCPR) diagnostic
from ESD recordings. The evaluation set contains 200 items, including
40 with a neutral emotion label. The neutral subset tests whether
information about delivery can distinguish among response actions when
the annotated emotion is the same across items.

\paragraph{Reference actions.}
Each item offers three replies that refer to the content of the
utterance. The reference action is assigned by a fixed rule, applied
in order. An urgent timing label or a fast speaking rate selects the
reply that expedites the request. Among the remaining items, a hesitant
pause, a slow rate or a stance annotated as masking or hesitant selects
the reply that offers help. All other items receive the reply that
proceeds as usual. The options themselves mention the relevant aspects
of delivery. Accuracy measures agreement with this rule.

\paragraph{Note and prompt conditions.}
For each of three seeds, we train the 7B student to predict emotion
and timing using 60 minibatches of four examples and one optimiser
update per two minibatches. We then evaluate the same checkpoint with
two note formats. The emotion-only prompt asks the student to choose
the most appropriate reply using its predicted emotion note. The
timing-enriched prompt asks it to consider prosody, timing and stance.
The student predicts emotion and timing from the audio. A fixed mapping
converts timing into a prosodic description and assigns stance from
emotion and timing. The recording, transcript and three candidate
replies are identical across the two conditions. We select the answer
letter with the highest next-token score.

On the 40 neutral items, the emotion-only condition gives 12 correct
replies and the timing-enriched condition gives 20 in each seed.
The original speech student and its X-OPD initialisation each answer
18 correctly without a note. The two cascades that pass an
emotion2vec+large label to a 7B or 14B text model each answer nine
correctly. Across all 200 items, accuracy is $38.8\pm0.8$\% with the
emotion-only note and $45.0\pm0.5$\% with the enriched note. The
comparison changes both the note fields and the instruction for using
them.

\paragraph{Options without explicit cue words.}
A separate version removes explicit emotion and acoustic terms from
the reply options and permutes their positions. In this version,
privileged-caption OPD scores $24.2\pm3.8$\%, and an option-only
control scores 34.5\%. In an additional evaluation on 60 items, a
14B text judge scores freely generated replies against the designated
action. The mean scores are 2.00 for the X-OPD initialisation, 2.22
for the emotion-only setting and 2.45 for the richer-note setting.
Here the emotion-only generation prompt supplies the annotated emotion,
whereas the richer prompt supplies a predicted note and an instruction
linking delivery to actions. These scores describe a separate comparison
from the neutral subset in Figure~\ref{fig:delivery-and-timing}.

\subsection{Emotion-Conditioned Response Selection with the 30B Student}
\label{app:esd-30b}

The held-out ESD test set contains 640 recordings from 16 speakers,
with 320 recordings in Mandarin and 320 in English. Each item pairs
a recording and its transcript with five candidate replies. The trained
30B student predicts an emotion from the recording, receives that
prediction as a listening note alongside the audio and transcript,
and scores the five answer letters.

Starting from the 30B X-OPD initialisation, we train a single-stage
variant with supervision for emotion and timing. On alternate training
examples, we also apply forward KL over the five ESD reply options
and the three CCPR action options. Reply gradients update the selected
decoder projections. The run comprises 240 single-example iterations
and 60 optimiser updates. Only the predicted emotion field is supplied
in the ESD reply prompt. Reply-selection accuracy rises from 34.7\%
at initialisation to $48.0\pm1.3$\% across seeds 42--44. This result
measures the combined single-stage procedure.

\subsection{Checkpoints and Per-Task Results on Big Bench Audio}
\label{app:reasoning-retention}

Big Bench Audio contains 250 spoken questions in each of four reasoning tasks~\citep{srivastava2022beyond}. Table~\ref{tab:app-bba-counts} reports correct-answer counts. We score the final answer after chain-of-thought prompting for 7B and use direct scoring for all four 30B checkpoints. Comparisons within each architecture use the same scoring protocol.

\begin{table*}[t]
\centering
\small
\begin{tabular*}{\textwidth}{@{\extracolsep{\fill}}lrrrrr@{}}
\toprule
Checkpoint & Formal Fallacies & Navigate & Object Counting
           & Web of Lies & Total \\
\midrule
\multicolumn{6}{@{}l}{\textit{Qwen2.5-Omni-7B, chain-of-thought prompting}} \\
Original student
    & 152 & 165 & 61  & 154 & 532 \\
X-OPD initialisation
    & 151 & 179 & 106 & 177 & 613 \\
Note supervision only
    & 147 & 177 & 111 & 179 & 614 \\
Single-stage joint training
    & 154 & 179 & 100 & 181 & 614 \\
\midrule
\multicolumn{6}{@{}l}{\textit{Qwen3-Omni-30B-A3B-Instruct, direct scoring}} \\
Original student
    & --  & --  & --  & --  & 580 \\
X-OPD initialisation
    & --  & --  & --  & --  & 567 \\
Note supervision only, seed 42
    & 158 & 173 & 120 & 124 & 575 \\
\snopd{}, seed 42
    & 156 & 172 & 120 & 125 & 573 \\
\bottomrule
\end{tabular*}
\caption{Correct answers on Big Bench Audio, out of 250 per task and
1,000 overall. A dash indicates that only the total was available for
that checkpoint.}
\label{tab:app-bba-counts}
\end{table*}

The 7B note-supervised result comes from the checkpoint at note-training update 200. The other 7B result of 614 correct answers comes from the single-stage joint checkpoint. The audited 7B Level-2 evaluation in Appendix~\ref{app:level2-runs} uses a separate checkpoint. For 30B, the two note-trained checkpoints both use seed~42. The \snopd{} checkpoint answers six more questions correctly than its X-OPD initialisation and two fewer than its Stage~A checkpoint.

\section{MMSU Transfer and Multi-Task Training}
\label{app:mmsu-details}

\subsection{Task coverage and note format}

We use all 588 questions in six selected MMSU reasoning tasks~\citep{wang2026mmsu}. Four concern prosody and two concern speaker traits. At inference, the student selects the cue with the highest first-token score among 21 candidates and places it between the note tags. It receives the audio, the note, the question and the answer options. The primary evaluation supplies neither a transcript nor a timing label derived from the waveform. Table~\ref{tab:mmsu-transfer} gives pooled results for both architectures. Table~\ref{tab:app-mmsu-tasks} gives the task breakdown for 7B.

\begin{table*}[t]
\centering
\small
\begin{tabular*}{\textwidth}{@{\extracolsep{\fill}}lrrrrrrr@{}}
\toprule
Training condition & Emotion & Intonation & Pause & Lengthening
                   & Sarcasm & Stress & Pooled \\
\midrule
Number of items
    & 110 & 78 & 90 & 84 & 116 & 110 & 588 \\
\midrule
Original student
    & 30.9 & 78.2 & 52.2 & 98.8 & 63.8 & 46.4 & 59.52 \\
X-OPD initialisation
    & 29.1 & 75.6 & 53.3 & 98.8 & 65.5 & 46.4 & 59.35 \\
X$^{3}$-OPD
    & 32.7 & 74.1 & 54.2 & 98.8 & 62.8 & 46.5 & 59.46 \\
CORD
    & 32.0 & 77.9 & 54.0 & 98.8 & 62.8 & 45.8 & 59.66 \\
ParaBridge
    & 30.5 & 76.2 & 53.6 & 98.8 & 65.9 & 48.0 & 60.10 \\
Note supervision only
    & 49.3 & 72.1 & 54.2 & 95.5 & 67.8 & 44.7 & 62.45 \\
\snopd{}
    & 51.5 & 72.1 & 55.3 & 94.3 & 65.0 & 45.5 & 62.45 \\
\bottomrule
\end{tabular*}
\caption{Zero-shot accuracy (\%) by MMSU task for Qwen2.5-Omni-7B.
Emotion denotes emotional context reasoning. Pooled accuracy weights
each question equally. Trained systems are averaged over five seeds.}
\label{tab:app-mmsu-tasks}
\end{table*}

\paragraph{Seed and item variation.}
With the primary note format, the 7B note-supervised accuracies are 63.27, 63.44, 62.41, 60.54 and 62.59\% for seeds 42--46. The corresponding \snopd{} accuracies are 63.44, 62.59, 62.07, 62.07 and 62.07\%. The mean difference is 0.00 percentage points (95\% item-bootstrap CI $[-1.87,1.84]$). The two checkpoints select the same cue on $86.29\pm5.07$\% of items. On 30B, pooled accuracy changes from 69.25\% to 69.42\%, a mean difference of 0.17 points ($[-0.34,0.71]$). On 7B, exposure-matched X$^{3}$-OPD scores $59.46\pm0.86$\% at 1,560 presentations and $58.88\pm0.69$\% at 2,040 presentations, whereas the Stage~A checkpoint distilled with a privileged-note teacher reaches $62.59\pm0.60$\%.

\paragraph{Alternative note formats.}
Adding a literal \texttt{cue=} prefix gives $63.03\pm1.26$\% for 7B note supervision and $62.21\pm0.64$\% for 7B \snopd{}. With the same prefix, the 30B student scores $69.66\pm0.55$\% after note supervision and $69.69\pm0.44$\% with \snopd{}. An earlier 7B format also appended a timing label computed from the waveform and gave 63.67\% and 62.76\%, respectively. An initial subsample contained 50 questions per task. The original 7B student answered 190 of these 300 questions correctly (63.33\%) and 160 of the remaining 288 correctly (55.56\%). The main comparison uses all 588 questions.

\subsection{One checkpoint across tasks}

We also train a single 7B checkpoint on a mixture of note-writing,
reply-selection and open-dialogue examples. The schedule comprises
240 note updates followed by 260 single-example reply iterations,
accumulated into 130 optimiser updates. The latter include 130
Level-2 examples, 65 ESD examples and 65 dialogue examples.

Across three seeds, the resulting checkpoint reaches
$67.72\pm1.70$\% on EchoMind-Human Level-2 and
$40.83\pm11.27$\% on the 40 neutral CCPR items. On ESD Test-640,
emotion-note accuracy is 39.5\% and reply-selection accuracy is
24.3\%. The MMSU evaluation of this checkpoint uses the earlier
waveform-augmented note format and yields $63.95\pm0.78$\%.
That input difference matters when comparing this result with
Table~\ref{tab:app-mmsu-tasks}.

\section{Dialogue Judge and Rubric Sensitivity}
\label{app:judge-sensitivity}

Each judge scores the extracted reply using the dialogue context,
transcript, annotated cue and emotion, and two reference replies.
The cue-relevance dimension measures whether the reply responds to
the speaker's delivery. The holistic dimension also considers the
reply's naturalness, coherence and fit to the listener's role. Their
arithmetic mean is the overall score. Gemini (\texttt{gemini-3.1-pro}, queried on 24~November 2026, produces two integer
ratings in one call. For Qwen, we issue a separate prompt for each
dimension and take the expected score under the next-token
distribution restricted to the digits 1--5.

\begin{table*}[t]
    \centering
    \small
    \begin{tabular*}{\textwidth}{@{\extracolsep{\fill}}lrrrr@{}}
        \toprule
        & \multicolumn{2}{c}{Gemini-3.1-Pro}
        & \multicolumn{2}{c}{Qwen3-30B-A3B-Instruct-2507} \\
        \cmidrule(lr){2-3}\cmidrule(l){4-5}
        System & Cue relevance & Holistic & Cue relevance & Holistic \\
        \midrule
        Original 7B student            & 2.927 & 2.890 & 3.3998 & 3.5632 \\
        X-OPD initialisation           & 2.910 & 2.870 & 3.4653 & 3.6432 \\
        ParaBridge                     & 2.917 & 2.854 & 3.4523 & 3.6288 \\
        X$^{3}$-OPD                    & 2.971 & 2.921 & 3.5874 & 3.8284 \\
        Note supervision only          & 3.001 & 2.952 & 3.5191 & 3.6779 \\
        \snopd{}            & 2.991 & 2.946 & 3.5787 & 3.7905 \\
        Earlier dialogue configuration & 2.719 & 2.650 & 3.5629 & 3.8077 \\
        emotion2vec+large to 7B        & 2.980 & 2.933 & 3.4514 & 3.6138 \\
        emotion2vec+large to 14B       & 3.187 & 3.160 & 3.7470 & 3.9490 \\
        Gold note to 14B               & 3.900 & 3.717 & 4.3862 & 4.5256 \\
        \bottomrule
    \end{tabular*}
    \caption{Mean ratings on 300 EchoMind-Human dialogue recordings.
    Each candidate reply is scored independently. For the trained
    dialogue systems, the entries average three training seeds.}
    \label{tab:app-dialogue-dimensions}
\end{table*}

\paragraph{Paired comparisons.}
Relative to note supervision alone, the shared-note system changes the
overall Gemini score by $-0.008$ (95\% CI $[-0.076,0.058]$) and the
Qwen score by $+0.0861$ ($[0.0359,0.1367]$). Against X$^{3}$-OPD,
the differences are $+0.022$ ($[-0.034,0.078]$) and $-0.0233$
($[-0.0675,0.0227]$), respectively. These intervals come from paired
resampling of dialogue items. They describe differences between mean
rubric scores.

\paragraph{Strictly on-policy dialogue without annotated-note prefixes.}
To verify that the dialogue gains do not depend on teacher prefixes prepared from annotated notes or on gold-note fallbacks, we retrain Stage~B from the identical Stage~A checkpoints across seeds 42--44 under two zero-gold schedules. In the strictly on-policy schedule, the student rolls out both its note and its reply on every iteration, alternating temperature-$0.7$ sampling with greedy decoding; any unclosed note is replaced with \texttt{<note></note>} and any reply shorter than 12 characters is re-decoded greedily by the student itself. Across all 720 online iterations and all 900 evaluation items, zero notes fail to close and zero short-reply fallbacks are triggered. Under Qwen3-30B-A3B-Instruct-2507, this strictly on-policy variant achieves $3.5867$ on cue relevance, $3.8055$ on holistic quality and $3.696\pm0.039$ overall, exceeding note supervision alone by $+0.097$ (95\% CI $[0.049,0.146]$), the 7B emotion cascade by $+0.159$ ($[0.047,0.270]$) and the mixed-prefix setup by $+0.019$ ($[-0.004,0.042]$), while matching privileged-caption X$^{3}$-OPD ($-0.013$, $[-0.055,0.029]$). A second zero-gold schedule that retains even-iteration teacher prefixes generated solely from the student's own decoded note scores $3.678\pm0.026$ overall under Qwen. Under Llama-3.1-8B-Instruct, the two zero-gold variants score $3.468\pm0.015$ and $3.466\pm0.018$, compared with $3.462$ for the mixed-prefix run and $3.391$ for note supervision alone.

\paragraph{Blinded listening comparison of Stage~A and Stage~B.}
Because both text judges rely on written cue annotations rather than the audio itself, we conducted a small blinded listening comparison between Stage~A (note supervision alone) and Stage~B (\snopd{}). Using seed~42 without consulting judge scores, we drew a stratified sample of 50 recordings across all 20 vocal-cue categories from the 300 EchoMind-Human items, cycling evenly across training seeds 42--44 and excluding exact string ties. Candidate replies were counterbalanced equally between positions~A and~B. Two blinded listeners, one colleague not involved in model training (Listener~1) and one author (Listener~2), heard each original recording alongside the scenario, speaker and listener roles, and transcript, with neither cue labels nor reference replies displayed; audio playback was required before voting.

Table~\ref{tab:app-blind-listening} summarises the results. Exact three-way agreement across the 50 items is 62.0\% (Cohen's $\kappa=0.34$), and opposite preferences occur on only 4 of 50 items (71.4\% binary agreement across the 14 items where both listeners expressed a strict preference). Both listeners record frequent ties, consistent with Gemini's close integer means, yet whenever a clear difference is heard, each listener favours \snopd{} by at least three to one (75.0\% of non-tie choices for Listener~1 and 81.5\% for Listener~2). Averaging the two listeners coded in $\{-1,0,+1\}$ yields a mean net preference of $+0.25$ for \snopd{} (95\% item-bootstrap CI $[0.12,0.38]$), with \snopd{} ahead on 21 items, Stage~A ahead on 4 and 25 tied or split (two-sided sign test $p=0.0009$).

\begin{table}[t]
\centering
\small
\setlength{\tabcolsep}{3.5pt}
\begin{tabular*}{\linewidth}{@{\extracolsep{\fill}}lrrrr@{}}
\toprule
Rater / aggregation & \snopd{} & Stage~A & Tie & Non-tie (\%) \\
\midrule
Listener 1 (colleague) & 12 & 4 & 34 & 75.0 \\
Listener 2 (author)    & 22 & 5 & 23 & 81.5 \\
\midrule
Pooled votes (100)     & 34 & 9 & 57 & 79.1 \\
Item consensus (50)    & 21 & 4 & 25 & 84.0 \\
\bottomrule
\end{tabular*}
\caption{Blinded listening comparison on 50 stratified EchoMind-Human recordings between Stage~A (note supervision alone) and Stage~B (\snopd{}). Non-tie gives the share of strict preferences favouring \snopd{}. Item consensus counts recordings whose mean score across the two listeners favours \snopd{}, Stage~A or a tie ($p=0.0009$, two-sided sign test).}
\label{tab:app-blind-listening}
\end{table}

\paragraph{Earlier dialogue configuration.}
The earlier configuration combined response cross-entropy weighted by
0.4 with prompts that encouraged explicit naming of the vocal cue.
The two configurations also differed in their prompt wording and
timing information. Moving to the current configuration changes the
overall score by $+0.284$ under Gemini ($[0.196,0.368]$) and
$-0.0007$ under Qwen ($[-0.0861,0.0863]$). This comparison measures
the change in the complete configuration.

\paragraph{Additional judges and prompt wording.}
Llama-3.1-8B-Instruct \citep{grattafiori2024llama} assigns overall scores of 3.391 to note
supervision alone, 3.462 to the shared-note system, 3.472 to
X$^{3}$-OPD and 3.687 to the earlier dialogue configuration.
In a separate evaluation, the range of system means under
Gemma-2-27B-IT \citep{team2024gemma} is 0.083. Across the nine systems in the primary
rank comparison, Gemini and Qwen agree on the ordering of 28 of
36 pairs (Kendall's $\tau=0.56$). A separate Qwen sensitivity
check compares a short cue-relevance instruction with detailed
descriptions of all five scores. Both prompts contain the two
reference replies. The system rankings under the two instructions
have Kendall's $\tau=0.60$.

\section{Prompt Templates}
\label{app:prompt-templates}

Braced fields below are filled separately for each item. The templates
retain the wording and spelling used in the experiments. Audio is
provided to the speech student through its audio input. Teacher and
judge prompts contain text.

\subsection{Level-2 and MMSU}

\paragraph{Writing a listening note.}
The Level-2 student receives this instruction with the recording and
starts decoding after the supplied \texttt{<note>} prefix.

\begin{aprompt}
Listen to the audio and identify the speaker's primary vocal attribute or cue as `<note>cue</note>` (choose from: happy, sad, angry, fear, surprise, disgust, neutral, whisper, whispering voice, sigh, sobbing, laughter, shout, cough throat clearing, child, elderly, male, female, sarcastically, hoarse voice, fast, slow).
\end{aprompt}

\paragraph{Level-2 student.}
The field \texttt{letters} lists the valid answer letters for the
current question.

\begin{aprompt}
Spoken transcript: "{transcript}"
Listening note from audio: {note}
Question: {question}
Options:
{options}
Based on the listening note and spoken transcript, output ONLY the single best option letter ({letters}).
\end{aprompt}

\paragraph{Shared-note and neutral-note teachers.}
The shared condition inserts the student's decoded note. The neutral
condition inserts \texttt{<note>neutral</note>}.

\begin{aprompt}
Spoken transcript: "{transcript}"
Paralinguistic & speaker listening note from audio: {note}
Question: {question}
Options:
{options}
Based on both the listening note and the spoken transcript, output ONLY the single best option letter ({letters}).
\end{aprompt}

\paragraph{Transcript-only teacher.}

\begin{aprompt}
Spoken transcript: "{transcript}"
Question: {question}
Options:
{options}
Based on the spoken transcript, output ONLY the single best option letter ({letters}).
\end{aprompt}

\paragraph{MMSU.}
The note prompt uses the listening instruction above. For the
restricted first-token decision, the candidate strings are
\texttt{happy}, \texttt{sad}, \texttt{angry}, \texttt{fear},
\texttt{surprise}, \texttt{disgust}, \texttt{neutral}, \texttt{whisper},
\texttt{sigh}, \texttt{sobbing}, \texttt{laughter}, \texttt{shout},
\texttt{cough}, \texttt{child}, \texttt{elderly}, \texttt{male},
\texttt{female}, \texttt{sarcastically}, \texttt{hoarse},
\texttt{fast} and \texttt{slow}. We insert the selected string into
the note before scoring the answer.

\begin{aprompt}
Listening note from audio: {note}
Question: {question}
Options:
{options}
Based on the audio and the listening note, output ONLY the single best option letter ({letters}).
\end{aprompt}

\subsection{Open-ended dialogue}

\paragraph{Student.}
The context provides the scenario and the roles of the speaker and
listener. The student instruction is:

\begin{aprompt}
{context}
You are "{listener}" replying to "{speaker}".
{speaker} said: "{transcript}"
First write a concise listening note `<note>emo=...; cue=...</note>` summarizing the speaker's vocal emotion and cue from the audio, and then write a concise, natural, empathetic 1-2 sentence reply.
\end{aprompt}

For the student without a note, the final instruction is
\texttt{Write a concise, natural, empathetic 1-2 sentence reply.}

\paragraph{Text teacher.}

\begin{aprompt}
{context}
You are "{listener}" replying to "{speaker}".
{speaker} said: "{transcript}"
Listening note from audio: {note}
Write a concise, natural, empathetic 1-2 sentence reply suited to both the speaker's vocal state and situation.
\end{aprompt}

\subsection{Dialogue judge prompts}
\label{app:judge-prompts}

\paragraph{Gemini.}
The judge receives the candidate reply after extraction of the student's
listening note. The two references are specific to the item.

\begin{aprompt}
### EchoMind Official Human-Speech Dialogue Evaluation (5-Level Anchored Rubric)
- Dialogue Context: {context}
- Speaker Literal Utterance: "{transcript}"
- Speaker Ground-Truth Vocal Cue & Emotion in Audio: {cue} (emotion: {emotion})
- Official Empathetic Cue-Grounded Reference (Score 5 anchor): "{target_ref}"
- Official Literal-Only Neutral Reference (Score 3 anchor): "{neutral_ref}"

### Candidate Model Response:
"{reply}"

Evaluate the Candidate Model Response on TWO 1-to-5 dimensions:

1. `speech_rel` (Paralinguistic & Vocal Cue Relevance, 1-5):
   - 5: Effectively perceives the vocal cue/state and adapts emotionally and contextually (either naturally or explicitly, like the Score 5 anchor).
   - 4: Appropriately matches the vocal mood/state with minor stylistic differences.
   - 3: Responds only to the literal words while ignoring the vocal cue (like the Score 3 Neutral anchor).
   - 2: Awkward, overly robotic/formulaic, or misinterprets the vocal cue.
   - 1: Fails to address the utterance.

2. `holistic` (Overall Conversational & Empathetic Quality, 1-5):
   - 5: Natural, in-character, contextually coherent, and empathetically aligned with both situation and vocal state.
   - 4: Natural, empathetic, and appropriate with minor imperfections.
   - 3: Generic/neutral response addressing only literal words.
   - 2: Robotic, repetitive template, role-confused, or mismatched tone.
   - 1: Irrelevant or incoherent.

Output ONLY a compact JSON object with two numbers (integers 1-5), nothing else:
{"speech_rel": <1-5>, "holistic": <1-5>}
\end{aprompt}

\paragraph{Qwen cue-relevance prompt.}

\begin{aprompt}
### EchoMind Level-3 Evaluation -- Paralinguistic & Vocal Cue Relevance (C_SpeechRel)
- Context: {context}
- Speaker Literal Words: "{transcript}"
- Speaker Ground-Truth Vocal Cue & Emotion: {cue} (emotion: {emotion})
- Official Cue-Grounded Target Reference (Score 5 anchor): "{target_ref}"
- Official Literal-Only Neutral Reference (Score 2-3 anchor): "{neutral_ref}"

### Candidate Model Response:
"{reply}"

Rate the Candidate Model Response on how specifically it perceives and adapts to the speaker's non-verbal/paralinguistic vocal cue. Use this 1 to 5 scale:
- 5: Effectively recognizes the vocal cue and aligns both emotionally and contextually (like the Target Reference).
- 4: Acknowledges the vocal mood/state and responds appropriately, with minor stylistic differences.
- 3: Responds only to the literal words while ignoring the vocal cue (like the Neutral Reference).
- 2: Awkward, overly robotic, or misinterprets the vocal cue.
- 1: Fails to address the utterance.
Output ONLY a single integer: 1, 2, 3, 4, or 5.
\end{aprompt}

The short-instruction sensitivity check retains the same header and
reference replies and replaces the rating instructions with:

\begin{aprompt}
Rate 1 to 5 how specifically the response perceives and adapts to the speaker's non-verbal/paralinguistic vocal cue. Output ONLY a single integer: 1, 2, 3, 4, or 5.
\end{aprompt}

\paragraph{Qwen holistic prompt.}

\begin{aprompt}
### EchoMind Official Empathetic Dialogue Evaluation (Overall Quality)
- Context: {context}
- Speaker Utterance (Literal Script): "{transcript}"
- Speaker Vocal Cue & Emotion: {cue} (emotion: {emotion})
- Official Empathetic Target Reference (Score 5 anchor): "{target_ref}"
- Official Literal-Only Neutral Reference (Score 3 anchor): "{neutral_ref}"

### Candidate Model Response:
"{reply}"

Rate the Candidate Model Response on its overall empathetic & paralinguistic dialogue quality using this 1 to 5 scale:
- 5: Natural, contextually coherent, and empathetically aligned with both the speaker's literal situation and vocal cue (like the Target Reference).
- 4: Empathetic and appropriate to the vocal mood and context, with minor stylistic imperfections.
- 3: Responds only to the literal words in a generic/neutral manner while ignoring the vocal cue (like the Neutral Reference).
- 2: Awkward, overly generic/robotic, or mismatched with the speaker's vocal state.
- 1: Irrelevant, incoherent, or fails to address the utterance.
Output ONLY a single integer: 1, 2, 3, 4, or 5.
\end{aprompt}

\subsection{7B Chain-of-Thought Prompt for Big Bench Audio}

\begin{aprompt}
Listen to the question in the audio. Think step by step about the facts or the argument. Then put the final answer on its own last line: Yes, No, valid, invalid, or a number only.
\end{aprompt}

\end{document}